\pdfoutput=1
\documentclass[preprint,11pt]{elsarticle}
\usepackage[margin=2.5cm]{geometry}
\usepackage{amsmath,amssymb}
\usepackage{graphicx}
\usepackage{booktabs}
\usepackage{xcolor}
\usepackage[colorlinks=true,linkcolor=blue!50!black,citecolor=blue!50!black,urlcolor=blue!50!black]{hyperref}
\biboptions{numbers,sort}
\ifdefined\pdftrailerid
\pdftrailerid{}
\fi
\hypersetup{pdfcreator={},pdfproducer={}}
\graphicspath{{figures/}}
\makeatletter
\def\ps@pprintTitle{\let\@oddhead\@empty\let\@evenhead\@empty\def\@oddfoot{\hfil\thepage\hfil}\let\@evenfoot\@oddfoot}
\makeatother

\begin{document}

\begin{frontmatter}

\title{Learned wait predictions at battery swap stations: online updating helps riders while nightly retraining harms them}

\author[hust,cei]{Toan Thang Nguyen\corref{cor1}}
\ead{thang.nt227068@sis.hust.edu.vn}
\author[nyu]{Daniel Chung}
\author[cei,cecs]{Duc Tran Trung}
\author[cei,cecs]{Doanh Nguyen-Ngoc\corref{cor1}}
\ead{doanhnn@vinuni.edu.vn}
\cortext[cor1]{Corresponding authors}
\affiliation[hust]{organization={Faculty of Mathematics and Informatics, Hanoi University of Science and Technology},
city={Hanoi}, country={Vietnam}}
\affiliation[cei]{organization={Center for Environmental Intelligence, VinUniversity}, city={Hanoi}, country={Vietnam}}
\affiliation[nyu]{organization={Tandon School of Engineering, New York University}, city={Brooklyn, NY}, country={USA}}
\affiliation[cecs]{organization={College of Engineering and Computer Science, VinUniversity}, city={Hanoi}, country={Vietnam}}

\begin{abstract}
Swap stations for electric motorbikes publish how many charged batteries each cabinet holds, but the display reaches riders with a delay. Riders acting on the same old display can empty the cabinets it shows as full. An app could instead learn the wait at each cabinet from the waits that riders actually meet. We study such an app with an agent based model of riders and swap cabinets on a district road network in Hanoi over many working days. The app predicts the wait from the delayed display and sends each rider to the cabinet with the least travel time plus predicted wait. A predictor shared by all riders and updated after every visit removes the cost of the delay, and a small neural network does better than current counts. Retraining the predictor each night on the previous day alone instead sets off a cycle of two days. Every second day then costs riders more than no information, even at loads where the delayed display does no harm. Blending each nightly fit with the previous model removes this cycle. Under overload only the neural network stays stable, and app users gain most when about half the riders use it.
\end{abstract}


\end{frontmatter}

\section{Introduction}
\label{sec:intro}

Many shared urban resources run short at the moment people need them, for example parking spaces~\cite{benenson2008}, bike sharing docks~\cite{fricker2016} and public chargers for electric vehicles~\cite{hsu2021}.
Operators therefore publish live reports of availability, which are meant to send people away from places where the resource has run out.
Traffic information serves drivers on congested roads in the same way~\cite{arnott1991}.
A public report can, however, change the situation that it describes~\cite{merton1936}.
When many people act on one forecast that a place will be quiet, that place fills up~\cite{arthur1994}.
Battery swap stations for electric motorbikes face the same problem.
At such a station a rider exchanges an empty pack for a charged one within a few minutes~\cite{mak2013}.
The station recharges each returned pack from the grid before it can hand that pack out again~\cite{ahmad2020}.
Riders choose a cabinet from a display of the packs that are ready, and this display reaches them with a delay.
Agents who choose shared resources from delayed reports of their use crowd together and then avoid each other in turn~\cite{klein2005}.
In queues, delayed information makes the system unstable once the delay passes a bound that depends on the arrival rate~\cite{pender2018}.

Machine learning is widely used to predict the availability of urban resources, for example the occupancy of charging stations~\cite{ma2022}, free parking spaces~\cite{rajabioun2015} and the demand at bike sharing stations~\cite{lin2018}.
Neural networks also predict traffic speeds from sensor records~\cite{ma2015}.
These predictors are trained and tested on records that the predictions themselves did not shape.
Predictions that change the outcome they predict are called performative~\cite{hardt2025}.
Retraining a performative predictor on the data it produced converges only when these data respond weakly to the predictor~\cite{perdomo2020}.
Recommendation systems that are trained on the behaviour they induce show such feedback and make their users more alike~\cite{chaney2018}.
An app that predicts the wait at swap cabinets is performative in this sense, because riders who follow it change the queues it predicts.
Published decision rules raise a related problem in classification, where people change their features in response to the rule~\cite{hardt2016}.
How often to refit a model whose data drift over time is an open design question in online learning~\cite{gama2014}.

Transport research has long studied how travellers learn from experience and adjust their choices from one day to the next~\cite{horowitz1984}.
Such adjustment processes may settle at an equilibrium or keep moving around it~\cite{cantarella1995,watling2013}.
Live traveller information interacts with this learning and changes the paths that the network follows over time~\cite{benakiva1991}.
The benefit of information also depends on the share of travellers who receive it~\cite{mahmassani1991}.
Experiments show that drivers combine information with their own experience when they choose paths~\cite{benelia2010,bogers2005}.
In repeated games of path choice, players keep switching between paths and do not settle at the equilibrium~\cite{selten2007}.
In all of these studies, however, travellers learn and the information itself stays fixed.
Routing apps that send many drivers along the same shortest paths can raise congestion for other road users~\cite{thai2016}.
Information shared by all drivers can even raise travel times at equilibrium~\cite{acemoglu2018}.
Whether an app that learns from the waits of its own users removes such effects, or creates new ones, has not been studied.

We use an agent based model to study an app that learns the wait at battery swap cabinets from the waits its users meet~\cite{epstein2006}.
The model runs on the road network of a residential district of Hanoi in GAMA, a platform for spatial agent based models~\cite{taillandier2019geo}.
Riders see the number of ready packs at each cabinet with a delay, and the app turns this number and the travel time into a predicted wait.
Each rider then goes to the cabinet with the least travel time plus predicted wait, so the model couples queueing at cabinets with learning across days~\cite{watling2003}.
First (Q1), we ask whether a predictor learned from delayed counts removes the cost of the delay, and whether pooling the waits of all riders matters~\cite{bazzan2014}.
Second (Q2), we ask how the timing of the updates matters, after every visit or once each night on the records of the day~\cite{zhang2021}.
Third (Q3), we ask how the gains depend on the load of the network and on the share of riders who use the app~\cite{das2017}.

Our main contributions are as follows.
First, an app that pools the waits of all riders and updates after every visit removes the extra cost of delayed counts, whereas riders who learn alone improve slowly~\cite{benelia2010}.
A small neural network that also reads the recent trend of the display does better than a display of current counts, which still makes riders crowd at the same cabinets~\cite{klein2005}.
Second, refitting the predictor each night on the previous day alone sets off a cycle of two days, and every second day costs riders more than having no information.
Unlike crowding on delayed counts, which needs a high load~\cite{pender2018}, this cycle appears at every load we test.
As theory suggests for retraining with damped steps~\cite{mendler2020}, blending each nightly fit with the previous model removes the cycle.
Third, under overload the linear predictor updated after every visit oscillates and costs more than the delayed display, whereas the neural network stays stable.
As in the minority game~\cite{challet1997}, app users gain most when only part of the riders use the app.
The benefit for riders without the app depends on the share of users, as known for traffic information~\cite{chorus2006}, and appears only once many riders use the app.

\section{Model and methods}
\label{sec:model}

\begin{figure}[t]
\centering
\includegraphics[width=\textwidth]{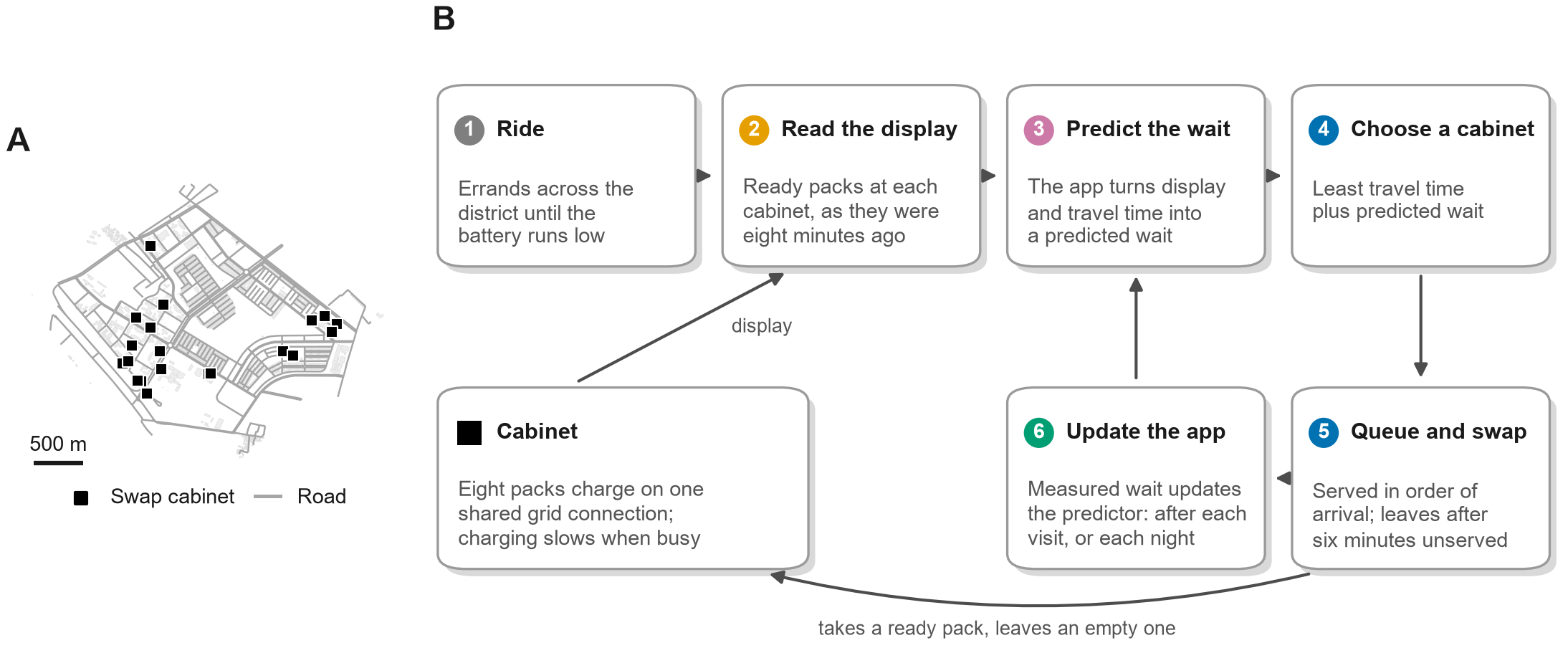}
\caption{\textbf{The app turns a delayed display of ready packs into a predicted wait and learns from the waits that riders meet.} (A) Road network of Vinhomes Ocean Park, Hanoi, with the 20 swap cabinets at 17 locations. (B) What riders, cabinets and the app do. A rider rides errands until the charge of the pack falls below $\sigma_{\rm seek}$, reads the display of ready packs as it was $\tau$ minutes earlier, and goes to the cabinet with the least travel time plus predicted wait (equation~\eqref{eq:learnchoice}). The rider queues, swaps and rides on, or leaves after the patience $\theta$. The measured wait updates the predictor after each visit or once each night (Section~\ref{sec:learners}). Packs charge on a connection shared by the $n$ slots of a cabinet.}
\label{fig:model}
\end{figure}

This section describes the road network model, the guidance rules that serve as references, the learned predictors and the experiments.
Figure~\ref{fig:model} summarises the model, and Table~\ref{tab:symbols} lists its parameters.

\begin{table}[t]
\centering
\caption{Model parameters. Values are listed by figure in Table~\ref{tab:values}.}
\label{tab:symbols}
\begin{tabular}{@{}ll@{}}
\toprule
Symbol & Meaning \\
\midrule
\multicolumn{2}{@{}l}{\emph{Network and riders}} \\
$N$ & number of cabinets \\
$n$ & number of packs (and charging slots) per cabinet \\
$M$ & number of riders \\
$v$ & riding speed \\
$\sigma_{\rm seek}$ & charge below which a rider seeks a cabinet \\
$\theta$ & patience, the wait after which a queueing rider chooses again \\
$\beta$ & cost of a stranding episode \\
\multicolumn{2}{@{}l}{\emph{Packs and charging}} \\
$Q$ & usable energy of a pack \\
$\rho$ & energy used per kilometre \\
$p_{\rm s}$ & largest charging power of one slot \\
$P$ & power of the grid connection of a cabinet \\
$e$ & charging efficiency \\
$\sigma^*$ & charge at which a pack can be handed out \\
\multicolumn{2}{@{}l}{\emph{Information}} \\
$\tau$ & delay of the display \\
$\kappa$ & ready packs worth one kilometre of detour in the stock rule \\
\multicolumn{2}{@{}l}{\emph{Learning}} \\
$\alpha$ & step size of the updates after every visit \\
$\lambda$ & penalty of the nightly least squares fit \\
$\omega$ & weight of the new nightly fit against the previous model \\
$\ell$ & time added to the wait of a rider who leaves a queue \\
$\phi$ & share of riders who use the app \\
\bottomrule
\end{tabular}
\end{table}

\subsection{Road network, riders and cabinets}
\label{sec:base}

The model represents riders of electric motorbikes, for example couriers, who swap packs at cabinets during working shifts of eight hours.
It runs in GAMA~\cite{taillandier2019geo} on 746 road segments from OpenStreetMap that cover Vinhomes Ocean Park, a residential district of Hanoi.
Its $N=20$ cabinets stand at 17 locations on the main connected part of the road network (Fig.~\ref{fig:model}A).
The sites come from a mapped dataset of charging and parking sites, so they are plausible locations and not verified cabinets.
Demand is synthetic. Riders travel along shortest paths to random destinations and draw a new destination on arrival.
A time step lasts ten seconds.

Each of the $M$ riders carries one pack.
The charge of the pack falls in proportion to the distance ridden, at $\rho$ per kilometre out of $Q$.
Once the charge falls below $\sigma_{\rm seek}$, the rider chooses a cabinet, travels there at speed $v$ and joins its queue.
Each cabinet serves its queue in order of arrival, and a swap takes two minutes.
A queueing rider who has waited longer than the patience $\theta$ applies the choice rule again at every step and leaves if the rule selects another cabinet.
A rider whose pack runs empty while seeking has a stranding episode and continues at walking speed.
Riders do not slow each other down on the road.

Each cabinet holds $n$ packs in charging slots.
The packs that are still charging share the grid connection of power $P$, and each receives at most $p_{\rm s}$, so charging slows when a cabinet is busy.
A pack can be handed out once its charge reaches $\sigma^*$.
The served rider receives the fullest ready pack and leaves the returned pack, which keeps its remaining charge.
Packs and stored energy are therefore conserved.
Section~\ref{sec:si-base} gives the equations of energy use and charging.

\subsection{Displays and reference rules}
\label{sec:regimes}

Let $S_c(t)$ be the number of ready packs at cabinet $c$ at time $t$, and $A_c(t)$ the estimated time until cabinet $c$ next has a ready pack.
Riders see these quantities as they were $\tau$ minutes earlier, $\hat S_c(t)=S_c(t-\tau)$ and $\hat A_c(t)=A_c(t-\tau)$, which we call the delayed display.
Four rules without learning serve as references.
For the distance $d_c$ from the rider to cabinet $c$, a rider who must swap chooses
\begin{equation}\label{eq:choice}
c^\star=\begin{cases}
\arg\min_c\ d_c & \text{no information},\\[2pt]
\arg\max_c\ \big(\hat S_c-\kappa\, d_c\big) & \text{stock rule},\\[2pt]
\arg\min_c\ \big(t_c+\hat A_c\big) & \text{estimated time of availability},
\end{cases}
\end{equation}
where $t_c=60\,d_c/v$ is the travel time in minutes.
The fourth reference is the stock rule with current counts ($\tau=0$).
Distances are straight lines, while riders travel along roads.

\subsection{Learned wait predictors}
\label{sec:learners}

The app predicts, for every cabinet, the wait $\hat w_c$ that a rider would meet there, that is, the time from arrival to service.
A rider who uses the app goes to the cabinet with the least travel time plus predicted wait,
\begin{equation}\label{eq:learnchoice}
c^\star=\arg\min_c\ \big(t_c+\hat w_c\big).
\end{equation}
The linear predictor uses the displayed share of ready packs $s_c=\hat S_c/n$ and the scaled travel time $u_c=t_c/10$,
\begin{equation}\label{eq:linear}
\hat w_c=\mathbf{w}\cdot\mathbf{x}_c,\qquad \mathbf{x}_c=(1,\ s_c,\ u_c,\ s_c u_c).
\end{equation}
Every predictor starts from the stock rule.
With initial weights $\mathbf{w}=(5,\,-60n/v,\,0,\,0)$, equation~\eqref{eq:learnchoice} selects the same cabinet as the stock rule with $\kappa=1$ pack per kilometre, because the constant does not change the ranking.

After each visit, the app receives the measured wait $y$ of the rider.
A rider who leaves a queue reports the time waited plus a penalty $\ell$, because the visit cost more than its wait.
Three update schedules are compared.
Updated after every visit, the predictor follows the normalised least mean squares rule
\begin{equation}\label{eq:nlms}
\mathbf{w}\leftarrow\mathbf{w}+\alpha\,\frac{y-\mathbf{w}\cdot\mathbf{x}}{1+\lVert\mathbf{x}\rVert^2}\,\mathbf{x},
\end{equation}
where $\mathbf{x}$ holds the inputs of the chosen cabinet at the moment of the decision.
A shared predictor is updated with the waits of all riders, whereas a predictor of one rider is updated only with the waits of that rider.
Retrained each night, the shared predictor stores the inputs and waits of the day.
At the end of the day it fits a penalised least squares regression to these records and blends the fit with the previous weights,
\begin{equation}\label{eq:nightly}
\mathbf{w}_{\rm fit}=\arg\min_{\mathbf{z}}\ \sum_{k}\big(y_k-\mathbf{z}\cdot\mathbf{x}_k\big)^2+\lambda\lVert\mathbf{z}\rVert^2,\qquad
\mathbf{w}\leftarrow(1-\omega)\,\mathbf{w}+\omega\,\mathbf{w}_{\rm fit}.
\end{equation}
With $\omega=1$ the app keeps only the new fit, and with $\omega<1$ it keeps part of the previous model.

The neural network predictor has seven inputs. Besides $s_c$, $u_c$ and their product, it reads the change of $s_c$ over the last four minutes and the mean displayed share of the two nearest other cabinets. It also reads the mean displayed share of all cabinets and the time of day as a share of the shift.
Two inner layers of 16 hyperbolic tangent units lead to one output, the predicted wait divided by ten.
Before the first day, the network is trained to reproduce the initial linear predictor, so it also starts from the stock rule.
Updated after every visit, the network keeps a replay buffer of the most recent visits~\cite{lin1992}.
After every 16 new visits it takes two steps of the Adam method~\cite{kingma2015} on minibatches drawn from this buffer.
Retrained each night, the buffer holds only the visits of the day, the network makes several passes over them at night, and the buffer is then emptied.
The minibatches are drawn from a separate random stream, so training does not change the random draws of the simulation.
Section~\ref{sec:si-learn} gives the details.

In the runs with partial adoption, a share $\phi$ of riders, drawn at random, use the shared neural network app.
The other riders apply the stock rule to the delayed display.

\subsection{Working days, experiments and measurements}
\label{sec:experiments}

Each run covers several working days.
At the end of each shift, all packs are fully charged again, riders start from new random locations with new charges, and all accounts are cleared.
The predictor keeps what it has learned, and the random stream of the run continues from one day to the next.
Learning runs last 20 days at 200 riders and 15 days at 130 and 280 riders and in the adoption runs.
The reference rules carry no state between days, so their runs last three days.
Every setting is run with five seeds.

The access cost of a rider is the time spent travelling to a cabinet and waiting there, plus $\beta$ for each stranding episode.
We report the mean over riders in minutes per rider per shift, and in the adoption runs separately for riders who use the app and riders who do not.
The share of empty cabinets is the share of cabinets without a ready pack, averaged over the second half of the shift.
The day to day variation of a run is the standard deviation of its daily cost.
To show how much a predictor relies on the display, we measure the display effect.
This is the change in predicted wait when the display of a cabinet goes from empty to full, for a nearby cabinet and the other inputs at middle values (Section~\ref{sec:si-learn}).
For learning runs we average each run over its last five days, and for reference runs over all days.
Intervals are percentile bootstrap intervals of the mean over runs at the 95\% level.

With learning switched off, the model reproduces the results of the model without the learning extension run for run.
A linear predictor that is never updated reproduces the stock rule exactly (Section~\ref{sec:si-verify}).
Two learning runs are shorter than planned, because the simulation platform stopped them (Section~\ref{sec:si-runs}).
The next section uses these runs to answer the three questions.

\section{Results}
\label{sec:results}

The three subsections below answer the three questions in the order in which the introduction posed them.

\subsection{Learning after every visit removes the cost of the delay}
\label{sec:q1}

\begin{figure}[t]
\centering
\includegraphics[width=\textwidth]{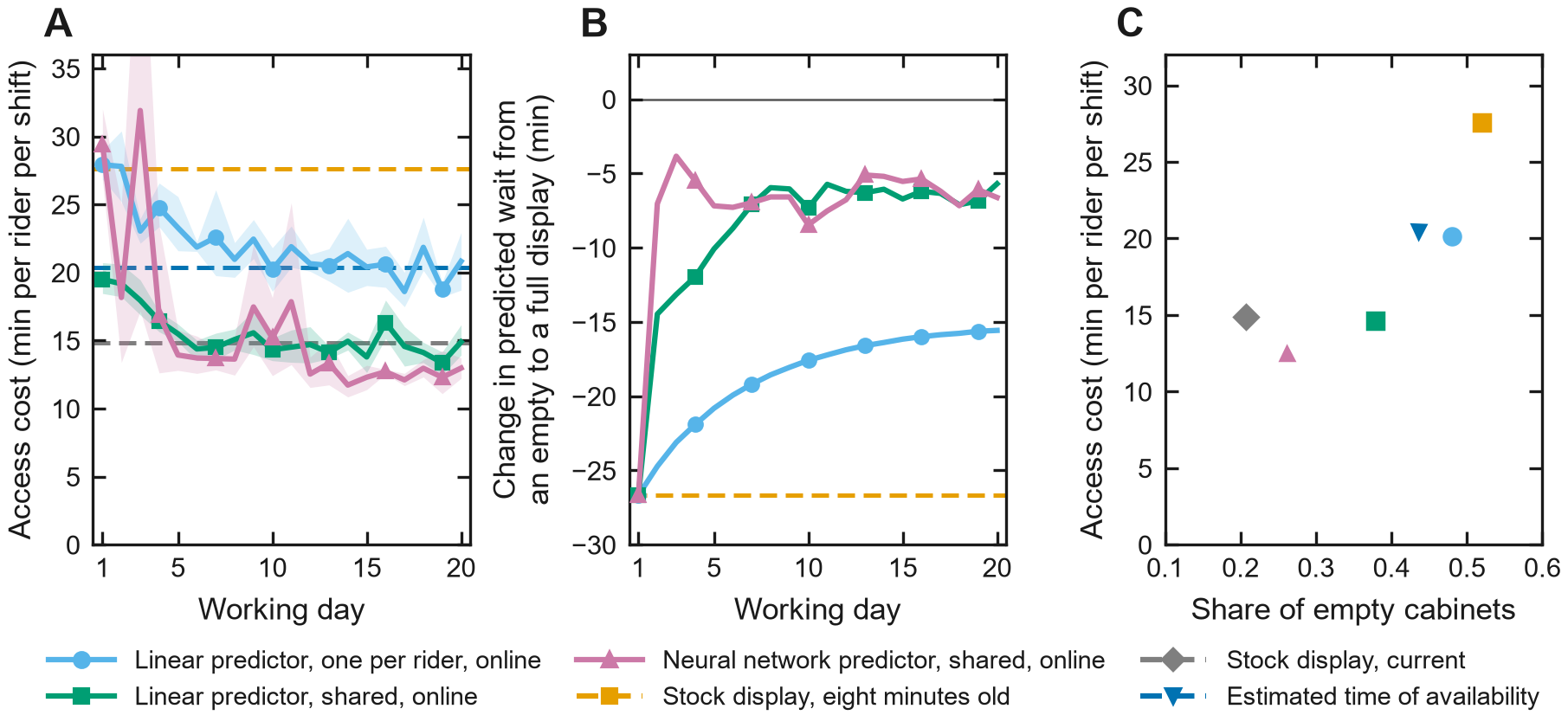}
\caption{\textbf{A predictor shared by all riders and updated after every visit removes the cost of a delayed display.} (A) Access cost per working day for the three predictors updated after every visit. Bands show 95\% bootstrap intervals over runs. Dashed lines show the reference rules. Riders without information pay about 105 minutes, which lies outside the plotted range. (B) Display effect used on each day, the change in predicted wait when the display of a nearby cabinet goes from empty to full. The dashed line shows the effect implied by the stock rule. (C) Access cost against the share of empty cabinets, averaged over the last five days of learning runs and over all days of reference runs. All panels: 200 riders, display eight minutes old, five runs per rule.}
\label{fig:online}
\end{figure}

This subsection asks whether a predictor learned from the delayed display removes the cost of the delay (Q1).
Figure~\ref{fig:online}A shows the daily access cost of the three predictors updated after every visit, at 200 riders and a display eight minutes old.
We observe that an app that learns from all riders lowers the cost quickly.
The shared linear predictor reaches the cost of a display of current counts within about a week, and the neural network predictor falls below it.
Riders who each learn alone improve slowly, and after twenty days they pay about as much as riders guided by the estimated time of availability.
Intuitively, a shared predictor receives the waits of all riders, so in one day it collects as many waits as a single rider meets in several months.

Figure~\ref{fig:online}B shows how strongly each predictor relies on the display.
We observe that every predictor learns to rely on the display much less than the stock rule does.
The two shared predictors settle within a few days at about a quarter of the initial display effect.
The predictors of single riders move in the same direction, but more slowly.
Intuitively, a display eight minutes old says little about the queue a rider will meet, because other riders have acted on the same display in the meantime.

Figure~\ref{fig:online}C relates the access cost to the share of empty cabinets for each rule.
We observe that the two measures do not rank the rules in the same order.
The neural network predictor and current counts give the lowest costs.
The shared linear predictor matches the cost of current counts but leaves clearly more cabinets empty.
Intuitively, the predictors learn waits and not stock, so they send riders to short queues even at cabinets whose next pack is still charging.
Learning after every visit thus removes the cost of the delay, provided that the app pools the waits of all riders.
The next subsection asks whether the timing of the updates matters.

\subsection{Retraining each night on the previous day sets off a cycle}
\label{sec:q2}

\begin{figure}[t]
\centering
\includegraphics[width=\textwidth]{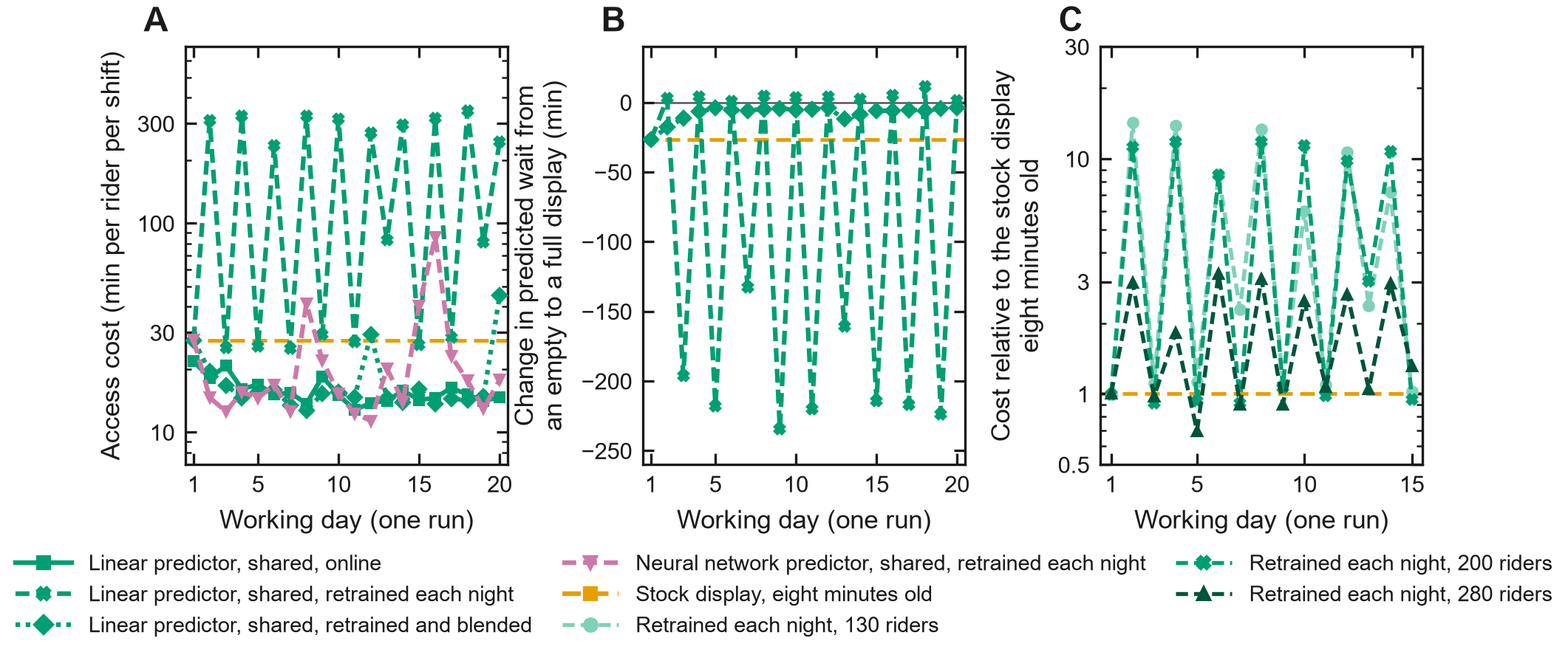}
\caption{\textbf{Retraining each night on the previous day alone sets off a cycle of two days at every load.} (A) Daily access cost in one run (seed 1) at 200 riders for the shared linear predictor updated after every visit, retrained each night ($\omega=1$) and retrained and blended ($\omega=0.3$), and for the neural network predictor retrained each night. The dashed line shows the stock rule. (B) Display effect used on each day of the same run for the two nightly schedules of the linear predictor. (C) Daily cost of the linear predictor retrained each night, relative to the stock rule at the same load, in one run (seed 1) at 130, 200 and 280 riders. All panels: display eight minutes old. The other runs are shown in Fig.~\ref{fig:runs}.}
\label{fig:nightly}
\end{figure}

This subsection asks how the timing of the updates changes the outcome (Q2).
Figure~\ref{fig:nightly}A shows the daily cost in one run at 200 riders for the shared linear predictor under three update schedules, and for the neural network predictor retrained each night.
We observe that retraining the linear predictor each night on the previous day alone sets off a cycle of two days.
On every second day the cost rises above that of riders without any information, and on most days between it returns to the level of the stock rule.
Averaged over the last five days of all runs, this schedule costs riders about five times as much as the stock rule (Table~\ref{tab:results}).
Blending each nightly fit with the previous model keeps the cost close to that of the predictor updated after every visit.
The neural network retrained each night stays low on most days but rises far above the stock rule on some (Fig.~\ref{fig:runs}).

Figure~\ref{fig:nightly}B shows the display effect that the linear predictor uses on each day of the same run.
We observe that the display effect changes sign from one day to the next.
After a day on which riders followed the display, the fit finds that full displays came with long waits.
On the next day the app therefore sends riders away from full cabinets, and they crowd at cabinets with few ready packs.
The fit of that day finds the opposite, and the app then relies on full displays far more than the stock rule does.
Intuitively, each fit describes a day that the previous fit has shaped, so the app keeps correcting its last correction.

Figure~\ref{fig:nightly}C shows the daily cost of the linear predictor retrained each night relative to the stock rule at three loads.
We observe the same cycle of two days at every load.
At 130 riders the delayed display costs riders no more than current counts, yet every second day still costs several times as much as the stock rule.
At 280 riders the cycle is weaker relative to the stock rule, because the stock rule itself already leaves most cabinets empty.
The timing of the updates therefore decides whether learning helps riders.
The next subsection turns to the load of the network and to adoption of the app.

\subsection{Load and adoption}
\label{sec:q3}

\begin{figure}[t]
\centering
\includegraphics[width=\textwidth]{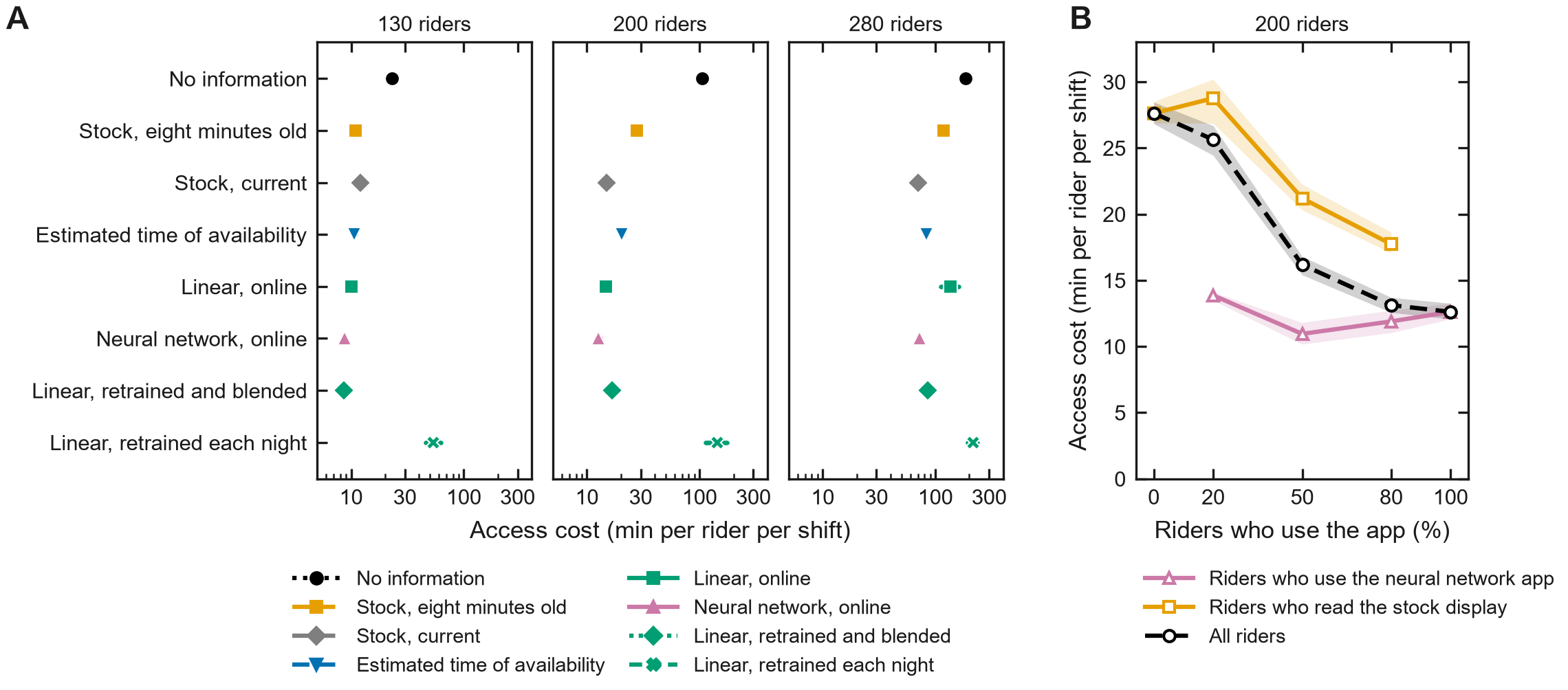}
\caption{\textbf{The neural network predictor helps at every load, and its users gain most when only part of the riders use it.} (A) Access cost of every rule at 130, 200 and 280 riders. Points show means over five runs and lines show 95\% bootstrap intervals, which are often narrower than the points. Learning runs are averaged over their last five days. (B) Access cost at 200 riders against the share of riders who use the neural network app ($\phi$), for app users, for riders who read the delayed display and for all riders. Bands show 95\% bootstrap intervals. The points at no adoption and full adoption are the stock rule and the shared neural network predictor. All panels: display eight minutes old.}
\label{fig:load}
\end{figure}

This subsection examines the third question (Q3), on load and adoption.
Figure~\ref{fig:load}A shows the access cost of every rule at three loads.
We observe that the neural network predictor updated after every visit gives the lowest or nearly the lowest cost at every load.
At 130 riders the blended nightly fit is about as good, and at 280 riders only current counts do slightly better.
The shared linear predictor updated after every visit behaves differently under overload.
It is among the best rules at the two lower loads, but at 280 riders it costs more than the delayed display itself.

Under overload, the display effect of the shared linear predictor changes sign several times within a run (Fig.~\ref{fig:overload}).
When a day starts with a positive display effect, the app sends riders away from full cabinets, and the cost of that day roughly triples.
Intuitively, when almost every cabinet is empty, the four inputs of the linear predictor cannot tell which cabinets will soon refill. A few long waits then move its weights strongly.
The neural network also reads the recent trend of the display and the state of nearby cabinets, and its predictions stay steady.

Figure~\ref{fig:load}B shows the access cost at 200 riders as a function of the share of riders who use the neural network app.
We observe that app users gain at every share, and they gain most when about half of the riders use the app.
Riders without the app gain nothing while few riders use it, but they gain clearly once half or more do.
The mean cost over all riders falls steadily as adoption rises.
Intuitively, the app learns where riders who follow the display will crowd and sends its users elsewhere.
This advantage shrinks once the crowd itself follows the app.
The neural network predictor thus helps at every load, while the linear predictor fails under overload, and riders without the app benefit only when many riders use it.

\begin{table}[t]
\centering
\caption{Access cost in minutes per rider per shift, with 95\% bootstrap intervals over five runs. Learning runs are averaged over their last five days and reference runs over all days. Display eight minutes old except where stated.}
\label{tab:results}
\small
\begin{tabular}{@{}lccc@{}}
\toprule
Guidance & 130 riders & 200 riders & 280 riders \\
\midrule
No information & 23.1 [20.6, 25.7] & 104.7 [102.3, 106.6] & 184.3 [180.3, 188.5] \\
Stock rule & 10.9 [10.8, 11.1] & 27.6 [26.8, 28.5] & 118.7 [117.1, 120.0] \\
Stock rule, current counts & 12.0 [11.8, 12.2] & 14.9 [14.5, 15.3] & 69.8 [68.5, 71.1] \\
Estimated time of availability & 10.6 [10.4, 10.9] & 20.4 [19.9, 20.9] & 82.7 [81.8, 84.1] \\
Linear, one per rider, after every visit & & 20.1 [19.7, 20.8] & \\
Linear, shared, after every visit & 10.0 [9.9, 10.1] & 14.7 [14.3, 15.0] & 135.1 [111.8, 160.4] \\
Neural network, shared, after every visit & 8.7 [8.6, 8.8] & 12.6 [12.1, 13.3] & 72.6 [71.5, 74.0] \\
Linear, retrained each night & 53.3 [45.9, 63.5] & 143.3 [113.2, 177.0] & 216.4 [190.1, 235.0] \\
Linear, retrained and blended & 8.6 [8.4, 8.7] & 16.8 [15.2, 18.8] & 85.0 [83.2, 86.5] \\
Neural network, retrained each night & & 31.3 [16.7, 50.7] & \\
\bottomrule
\end{tabular}
\end{table}

\section{Discussion}
\label{sec:discussion}

In our model, riders chose swap cabinets through an app whose predicted waits were learned from their own past visits.
We now return to the three questions and place each answer in the literature.

First, pooling the experience of all riders turns a delayed display into a useful signal.
A display several minutes old misleads riders because everyone reads it at once, the familiar mechanism of crowding on delayed reports~\cite{klein2005}.
The shared predictor does not need fresher data to correct this.
It learns from the waits that follow each display how much the display still says about the queue, and it discounts the display accordingly.
Drivers in laboratory experiments also learn to weigh information against their own experience~\cite{bogers2005}, but each of them learns from few trips.
An app sees in one day what a single rider sees in months, which is why riders who learn alone stay close to the guidance by estimated time of availability.
Recurrent neural networks and graph models predict occupancy and demand well on historical records~\cite{ma2022,lin2018}.
Our results show that a small network with the trend of the display and the state of nearby cabinets also works when its own advice shapes the records.
The share of empty cabinets and the cost of riders disagree on which rule is best, so availability alone is a poor guide to access~\cite{widener2018}.

Second, the timing of the updates matters more than the form of the predictor.
A predictor refitted each night on the previous day alone fits a world that its previous version created, which is the setting of performative prediction~\cite{perdomo2020}.
In that setting repeated retraining converges only when the data respond weakly to the model, and here they respond strongly.
The resulting cycle of two days resembles the cobweb cycle of markets in which producers plan the output of each season from the previous season~\cite{ezekiel1938}.
Its cause, however, is not the riders but the training schedule.
The same riders, the same display and the same predictor settle when updates are small and frequent, or when each nightly fit keeps part of the previous model.
This agrees with the convergence of repeated retraining with damped steps~\cite{mendler2020}.
Methods for drift in streaming data usually assume that the drift comes from outside the model~\cite{gama2014}, whereas here the model causes it.
A nightly refit on the latest data is a common way to keep a deployed predictor current, so this failure is a practical risk and not only a theoretical one~\cite{hardt2025}.
At the main load it cost riders about five times as much as the delayed display it was meant to improve.

Third, the gains of learning depend on the load and on how many riders follow the app.
Under overload almost every cabinet is empty, and a predictor with few inputs cannot tell where packs will appear soon.
The neural network uses the trend of the display and nearby cabinets, much as spatial models of traffic speed use neighbouring sensors~\cite{ma2015}.
With partial adoption, the app works best for its users when the other riders still follow the display, which is the logic of the minority game~\cite{challet1997}.
The benefit spreads to riders without the app only once most riders use it.
For traffic information, the value of information to informed and uninformed drivers also depends on the share of informed drivers~\cite{mahmassani1991}.
Routing apps can likewise shift congestion onto road users who do not follow them~\cite{thai2016}.
An operator who offers such an app therefore decides not only how to predict but also who receives the prediction, which is a question of information design~\cite{kamenica2011,das2017}.

Several limitations qualify these results.
Demand is synthetic, the cabinet sites are plausible but not verified, and the network covers one district~\cite{grimm2020}.
The penalty for leaving a queue is an assumption, and riders follow the app without second thoughts.
Riders who learn how the app behaves could respond strategically, as in strategic classification~\cite{hardt2016}.
Each setting rests on five runs, which suffice for the large differences reported here but not for small ones.
A minimal model on a ring of identical cabinets gives the same ranking of update schedules, except that the neural network retrained each night is stable there (Section~\ref{sec:si-ring}).
Future work could test predictors trained on field records of swap stations, predictors that announce waits as service systems do~\cite{allon2011,ibrahim2018}, and apps that explore cabinets to learn faster~\cite{zhang2021}.

Learning the wait from the riders' own visits can remove the shortages that delayed displays create, but only if the app learns in small steps.
Refitting each night on the previous day alone turns the same data into a new cause of shortage, so when to learn matters as much as what to learn~\cite{watling2003}.

\section*{Declaration of generative AI and AI-assisted technologies in the writing process}
During the preparation of this work the authors used Claude (Anthropic) to assist with programming the simulation experiments and with drafting the text. After using this tool, the authors reviewed and edited the content as needed and take full responsibility for the content of the publication.

\section*{Data availability}
The GAMA model, the experiment plans with seeds, the simulation outputs and the analysis scripts are available from the corresponding author on reasonable request.

\section*{Acknowledgements}
This work is financially supported by VinUniversity, Center for Environmental Intelligence under Grant No.~VUNI.CEI.FS\_0015.

\bibliographystyle{elsarticle-num}
\bibliography{refs}

\clearpage
\appendix
\renewcommand{\thesection}{S\arabic{section}}
\renewcommand{\thefigure}{S\arabic{figure}}
\renewcommand{\thetable}{S\arabic{table}}
\renewcommand{\theequation}{S\arabic{equation}}
\setcounter{section}{0}
\setcounter{figure}{0}
\setcounter{table}{0}
\setcounter{equation}{0}

\begin{center}
{\Large\bfseries Supplementary information}
\end{center}

\section{Energy use, charging and the estimated time of availability}
\label{sec:si-base}

Let $\varepsilon_i$ be the charge of the pack of rider $i$, as a share of $Q$, and $\delta_i(t)$ the distance ridden during a time step of $\Delta t$ minutes.
The charge then evolves as
\begin{equation}\label{eq:si-energy}
\varepsilon_i(t+\Delta t)=\max\left(0,\ \varepsilon_i(t)-\frac{\rho\,\delta_i(t)}{Q}\right).
\end{equation}
A rider whose pack runs empty while seeking has one stranding episode and continues at five kilometres per hour.
Let $\sigma_{c,k}$ be the charge of the pack in slot $k$ of cabinet $c$, and $m_c$ the number of packs in that cabinet that are not full.
Each of these packs receives the power $p_c$, and its charge evolves as
\begin{equation}\label{eq:si-charge}
p_c=\min\left(p_{\rm s},\,\frac{P}{m_c}\right),\qquad
\sigma_{c,k}(t+\Delta t)=\min\left(1,\ \sigma_{c,k}(t)+\frac{p_c\,e\,\Delta t}{60\,Q}\right).
\end{equation}
The ready stock is the number of packs whose charge has reached $\sigma^*$,
\begin{equation}\label{eq:si-stock}
S_c(t)=\big|\{k:\sigma_{c,k}(t)\geq\sigma^*\}\big|.
\end{equation}
Charging an empty pack takes about 70 minutes at full slot power and about 119 minutes when all eight slots share the connection.
The estimated time until cabinet $c$ next has a ready pack is
\begin{equation}\label{eq:si-eta}
A_c(t)=\begin{cases}
0, & S_c(t)>0,\\[2pt]
\dfrac{60\,Q\,\big(\sigma^*-\max_k\sigma_{c,k}(t)\big)}{p_c(t)\,e}, & S_c(t)=0.
\end{cases}
\end{equation}
This estimate rests on the charging state alone and does not count riders who are already on their way.
Until a delayed observation exists, decisions use the earliest recorded observation.
At the start of each shift, every pack in every cabinet is full, and each rider starts with a charge drawn uniformly between $\sigma_{\rm seek}$ and one.

\section{Learned predictors}
\label{sec:si-learn}

\paragraph{Inputs and measured waits}
The inputs of a cabinet are computed when the rider makes the choice, and the app stores the inputs of the chosen cabinet.
When the rider is served, the measured wait is the time from arrival at the cabinet to service.
A rider who leaves a queue after the patience $\theta$ reports the time waited plus $\ell$.
A rider who leaves for another cabinet and is served there produces a second record for the second cabinet.

\paragraph{Linear predictor}
The initial weights $\mathbf{w}=(5,\,-60n/v,\,0,\,0)$ give the predicted wait $5-60\,\hat S_c/v$ in minutes for a speed $v$ in kilometres per hour.
Adding the travel time $60\,d_c/v$ and dividing by $60/v$ shows that equation~\eqref{eq:learnchoice} then minimises $d_c-\hat S_c$, which is the stock rule with $\kappa=1$.
A rider who learns alone starts from the same weights and updates them only with own visits.
The nightly fit solves the normal equations of the penalised fit for the four weights exactly and requires at least ten records.

\paragraph{Neural network predictor}
The network has seven inputs, two inner layers of 16 hyperbolic tangent units and one linear output.
The output is the predicted wait divided by ten, and the loss is the mean squared error.
Before the first day, the network is fitted to the initial linear predictor, and the fitted weights are loaded at the start of every run.
Updated after every visit, the network keeps the 6000 most recent records and takes two Adam steps after every 16 new records, each on a minibatch of 64 records.
The learning rate is 0.002.
Retrained each night, the network takes as many Adam steps as ten passes over the records of the day require, and the buffer is then emptied.
Minibatches are drawn by a separate linear congruential generator, so training does not change the random draws of the simulation.

\paragraph{Display effect}
The display effect is the change in predicted wait when the displayed share of ready packs goes from zero to one.
For the linear predictor it equals the weight of $s_c$, which is the effect at a cabinet next to the rider.
For the neural network it is evaluated at a travel time of five minutes, no recent trend, a displayed share of one half at the neighbours and over the network, and the middle of the shift.
The stock rule implies an effect of $-60n/v$, about $-26.7$ minutes.
The value recorded at the end of a day is the one the app uses on the next day, and the figures plot it against the day of use.
For a rider who learns alone, we report the mean over riders.

\section{Verification}
\label{sec:si-verify}

With learning switched off, the learning model reproduces the daily outputs of the model without the learning extension for no information, the stock rule and the estimated time of availability, run for run with the same seeds.
A shared linear predictor that is never updated gives the same access cost as the stock rule to the last reported digit.
Runs are deterministic, so a run repeated with the same seed gives the same sequence of days.
We used this property to check that runs which were split over several batches join without a break.

\section{Runs and their length}
\label{sec:si-runs}

Table~\ref{tab:values} lists the parameter values by figure.
Every setting was run with seeds one to five.
The simulation platform stopped two runs of the shared neural network early.
At 200 riders the run with seed one ended after 15 of its 20 days, so the last five days of this setting average four runs.
At 280 riders the run with seed one ended after 14 of its 15 days, so it contributes four days to the last five.
One further run stopped on its eleventh day and was run again with the same seed.
The new run matched the first eleven days of the old one exactly.

\begin{table}[htbp]
\centering
\caption{Parameter values by figure. A time step lasts ten seconds, a shift lasts eight hours and a swap takes two minutes in all runs.}
\label{tab:values}
\begin{tabular}{@{}lll@{}}
\toprule
Symbol & Value & Figures \\
\midrule
$N$ & 20 & all \\
$n$ & 8 & all \\
$M$ & 200 & \ref{fig:online}, \ref{fig:nightly}A, \ref{fig:nightly}B, \ref{fig:load}B, \ref{fig:runs} \\
 & 130, 200, 280 & \ref{fig:nightly}C, \ref{fig:load}A \\
 & 280 & \ref{fig:overload} \\
$v$ & 18 km/h & all \\
$\sigma_{\rm seek}$ & 0.20 & all \\
$\theta$ & 6 min & all \\
$\beta$ & 12 min & all \\
$Q$ & 1.6 kWh & all \\
$\rho$ & 0.032 kWh/km & all \\
$p_{\rm s}$ & 1.5 kW & all \\
$P$ & 7 kW & all \\
$e$ & 0.92 & all \\
$\sigma^*$ & 0.95 & all \\
$\tau$ & 8 min & all \\
 & 0 & stock rule with current counts in \ref{fig:online}, \ref{fig:load}A \\
$\kappa$ & 1 pack/km & stock rule in all figures \\
$\alpha$ & 0.05 & linear predictors after every visit \\
$\lambda$ & 1 & linear predictors retrained each night \\
$\omega$ & 1, 0.3 & \ref{fig:nightly}, \ref{fig:load}A, \ref{fig:runs} \\
$\ell$ & 6 min & all learning runs \\
$\phi$ & 1 & all learning runs except \ref{fig:load}B \\
 & 0.2, 0.5, 0.8 & \ref{fig:load}B \\
\bottomrule
\end{tabular}
\end{table}

\section{Full results}
\label{sec:si-results}

\begin{figure}[htbp]
\centering
\includegraphics[width=\textwidth]{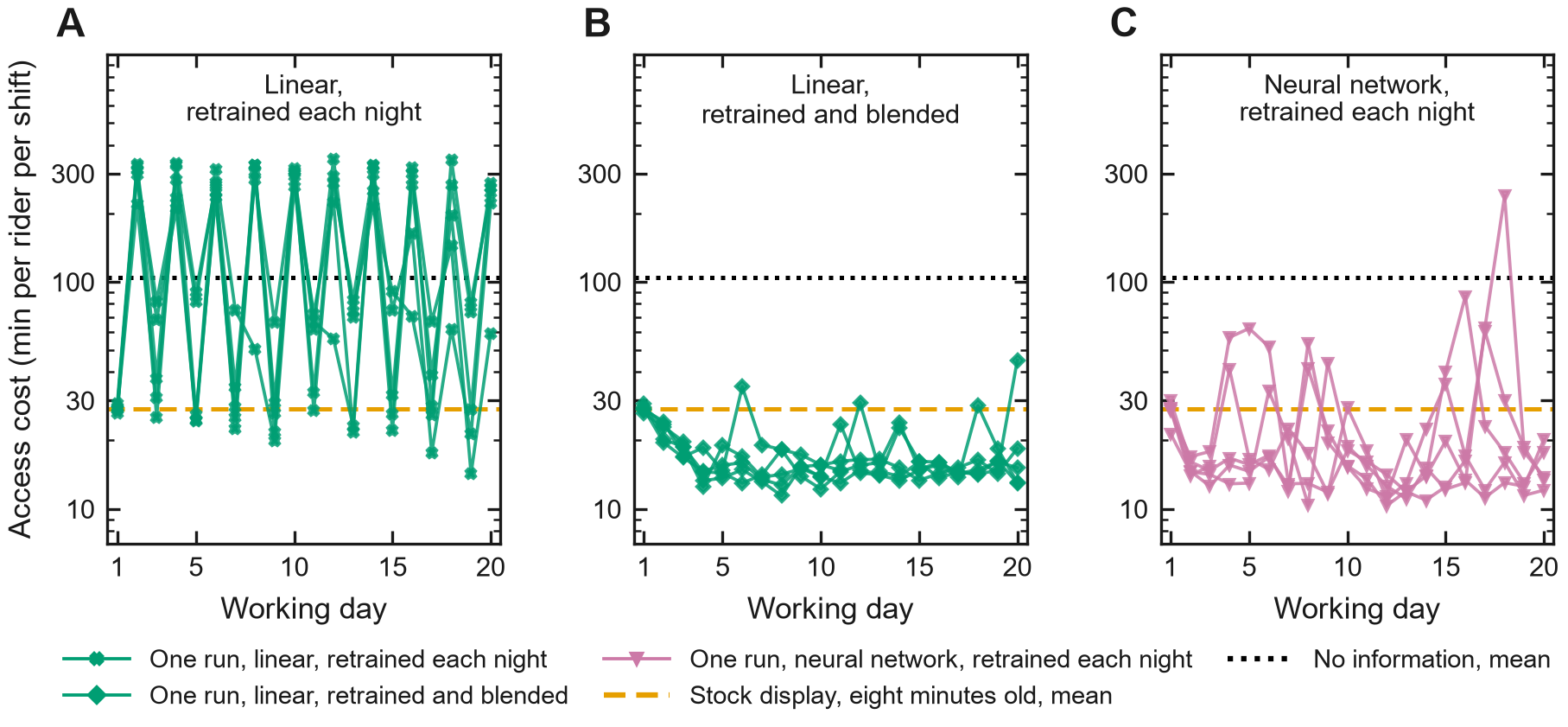}
\caption{\textbf{Only the linear predictor retrained each night on the previous day alone cycles in every run.} Daily access cost of every run at 200 riders, display eight minutes old. (A) Linear predictor retrained each night ($\omega=1$). (B) Linear predictor retrained and blended ($\omega=0.3$). (C) Neural network predictor retrained each night. Lines show the means of the reference rules.}
\label{fig:runs}
\end{figure}

\begin{figure}[htbp]
\centering
\includegraphics[width=\textwidth]{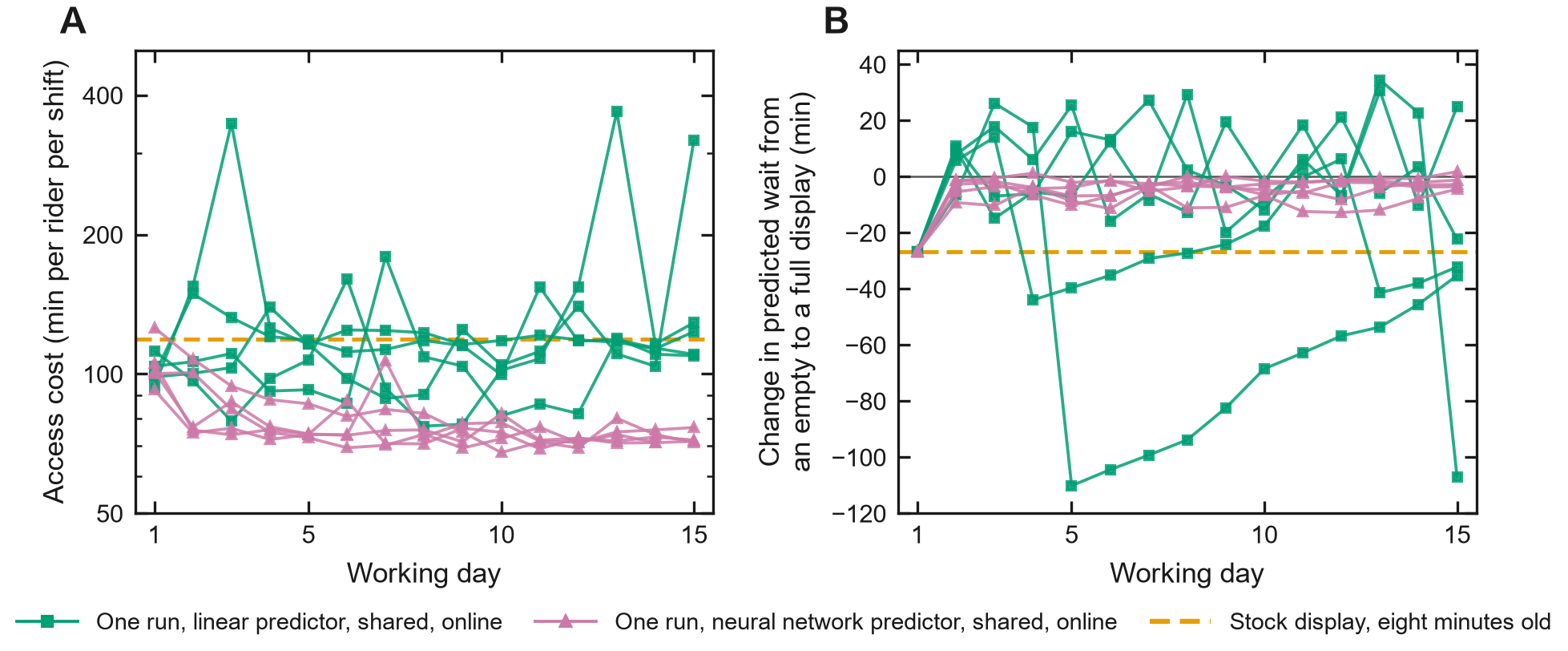}
\caption{\textbf{Under overload the display effect of the shared linear predictor changes sign, while the neural network stays steady.} Every run of the two shared predictors updated after every visit at 280 riders, display eight minutes old. (A) Daily access cost. The dashed line shows the mean of the stock rule. (B) Display effect used on each day. The dashed line shows the effect implied by the stock rule.}
\label{fig:overload}
\end{figure}

Table~\ref{tab:full} adds the share of empty cabinets and the variation between days to the access costs of Table~\ref{tab:results}.
Figure~\ref{fig:runs} shows every run of the three nightly schedules at 200 riders.
All five runs of the linear predictor retrained each night alternate between low and high days.
The blended fit stays close to the predictor updated after every visit.
The neural network retrained each night has days of high cost in several runs, and these days do not follow a fixed period.
Figure~\ref{fig:overload} shows the shared predictors updated after every visit at 280 riders.
The display effect of the linear predictor often turns positive, and a day of high cost follows most such days.
Table~\ref{tab:adoption} gives the costs with partial adoption, and Table~\ref{tab:trust} gives the display effects at 200 riders.

\begin{table}[htbp]
\centering
\caption{Access cost in minutes per rider per shift with 95\% bootstrap intervals over runs, mean share of empty cabinets in the second half of the shift, standard deviation of the daily cost within a run averaged over runs, and number of days per run. Learning runs are averaged over their last five days and reference runs over all days.}
\label{tab:full}
\small
\begin{tabular}{@{}lcccc@{}}
\toprule
Guidance & Access cost & Empty share & Variation & Days \\
\midrule
\multicolumn{5}{@{}l}{\emph{130 riders}} \\
No information & 23.1 [20.6, 25.7] & 0.20 & 6.2 & 3 \\
Stock rule & 10.9 [10.8, 11.1] & 0.08 & 0.4 & 3 \\
Stock rule, current counts & 12.0 [11.8, 12.2] & 0.01 & 0.2 & 3 \\
Estimated time of availability & 10.6 [10.4, 10.9] & 0.14 & 0.5 & 3 \\
Linear, shared, after every visit & 10.0 [9.9, 10.1] & 0.06 & 0.3 & 15 \\
Neural network, shared, after every visit & 8.7 [8.6, 8.8] & 0.04 & 0.5 & 15 \\
Linear, retrained each night & 53.3 [45.9, 63.5] & 0.13 & 47.8 & 15 \\
Linear, retrained and blended & 8.6 [8.4, 8.7] & 0.05 & 0.6 & 15 \\
\midrule
\multicolumn{5}{@{}l}{\emph{200 riders}} \\
No information & 104.7 [102.3, 106.6] & 0.36 & 7.2 & 3 \\
Stock rule & 27.6 [26.8, 28.5] & 0.52 & 1.9 & 3 \\
Stock rule, current counts & 14.9 [14.5, 15.3] & 0.21 & 0.4 & 3 \\
Estimated time of availability & 20.4 [19.9, 20.9] & 0.44 & 1.2 & 3 \\
Linear, one per rider, after every visit & 20.1 [19.7, 20.8] & 0.48 & 2.0 & 20 \\
Linear, shared, after every visit & 14.7 [14.3, 15.0] & 0.38 & 1.4 & 20 \\
Neural network, shared, after every visit & 12.6 [12.1, 13.3] & 0.26 & 0.7 & 20 \\
Linear, retrained each night & 143.3 [113.2, 177.0] & 0.34 & 103.7 & 20 \\
Linear, retrained and blended & 16.8 [15.2, 18.8] & 0.37 & 4.3 & 20 \\
Neural network, retrained each night & 31.3 [16.7, 50.7] & 0.35 & 27.5 & 20 \\
\midrule
\multicolumn{5}{@{}l}{\emph{280 riders}} \\
No information & 184.3 [180.3, 188.5] & 0.40 & 5.4 & 3 \\
Stock rule & 118.7 [117.1, 120.0] & 0.71 & 2.6 & 3 \\
Stock rule, current counts & 69.8 [68.5, 71.1] & 0.83 & 1.8 & 3 \\
Estimated time of availability & 82.7 [81.8, 84.1] & 0.75 & 1.8 & 3 \\
Linear, shared, after every visit & 135.1 [111.8, 160.4] & 0.60 & 42.8 & 15 \\
Neural network, shared, after every visit & 72.6 [71.5, 74.0] & 0.74 & 1.8 & 15 \\
Linear, retrained each night & 216.4 [190.1, 235.0] & 0.45 & 91.5 & 15 \\
Linear, retrained and blended & 85.0 [83.2, 86.5] & 0.70 & 4.8 & 15 \\
\bottomrule
\end{tabular}
\end{table}

\begin{table}[htbp]
\centering
\caption{Access cost in minutes per rider per shift at 200 riders against the share of riders who use the shared neural network app, with 95\% bootstrap intervals over runs. The other riders apply the stock rule to the display eight minutes old. Learning runs are averaged over their last five days.}
\label{tab:adoption}
\begin{tabular}{@{}cccc@{}}
\toprule
App users (\%) & App users & Other riders & All riders \\
\midrule
0 & & 27.6 [26.9, 28.5] & 27.6 \\
20 & 13.9 [13.5, 14.1] & 28.8 [27.1, 30.2] & 25.6 \\
50 & 11.0 [10.2, 11.8] & 21.2 [20.3, 22.2] & 16.2 \\
80 & 11.9 [11.0, 12.8] & 17.7 [17.0, 18.6] & 13.1 \\
100 & 12.6 [12.1, 13.3] & & 12.6 \\
\bottomrule
\end{tabular}
\end{table}

\begin{table}[htbp]
\centering
\caption{Display effect in minutes at 200 riders over the last five days of the learning runs, as the mean and the range of daily values over runs. The stock rule implies an effect of $-26.7$ minutes.}
\label{tab:trust}
\begin{tabular}{@{}lccc@{}}
\toprule
Predictor & Mean & Lowest & Highest \\
\midrule
Linear, one per rider, after every visit & $-15.7$ & $-16.0$ & $-15.3$ \\
Linear, shared, after every visit & $-6.6$ & $-11.3$ & $-4.0$ \\
Neural network, shared, after every visit & $-6.2$ & $-16.3$ & $-1.8$ \\
Linear, retrained each night & $-76.4$ & $-223.9$ & $11.7$ \\
Linear, retrained and blended & $-6.0$ & $-14.4$ & $-4.0$ \\
Neural network, retrained each night & $-7.5$ & $-12.9$ & $-1.0$ \\
\bottomrule
\end{tabular}
\end{table}

\section{A minimal model on a ring}
\label{sec:si-ring}

Before porting the learners to the road network, we tested them on a minimal model.
Sixteen identical cabinets with eight packs each stand at equal spacing on a ring road eight kilometres long.
Riders ride errands at 18 kilometres per hour, and a time step lasts thirty seconds.
Packs, charging, queues, patience and the display delay are as in the road network model.
The learners are the same, except that the neighbours of a cabinet are its two neighbours on the ring.
The neural network has two inner layers of 32 units, minibatches of 128 records and thirty passes over the records of each night.
A further learner has no display and lets each rider learn a wait for each cabinet from own visits.
Each run lasts thirty days, and we average its last ten days over eight runs.

On the ring the stock rule with a display eight minutes old costs riders more than no information (Table~\ref{tab:ring}).
Every shared learner updated after every visit removes this cost, and the neural network does about as well as the estimated time of availability or better.
The linear predictor retrained each night again alternates between low and high days, and its variation grows with the load.
Blending each nightly fit with weight $\omega=0.3$ gives 3.16 minutes at 135 riders and removes the cycle.
Unlike on the road network, the neural network retrained each night is as stable as the one updated after every visit.
With partial adoption, app users gain at every share, while riders without the app gain once a fifth of the riders use it.

\begin{table}[htbp]
\centering
\caption{Access cost in minutes per rider per shift on the ring, averaged over the last ten days of eight runs. The display is eight minutes old except in the last column. Values in brackets give the standard deviation of the daily cost within a run for the linear predictor retrained each night.}
\label{tab:ring}
\small
\begin{tabular}{@{}lcccc@{}}
\toprule
Guidance & 100 riders & 135 riders & 170 riders & 135 riders, $\tau=16$ \\
\midrule
No information & 2.48 & 3.84 & 16.28 & 3.84 \\
Stock rule & 7.81 & 11.40 & 35.31 & 16.03 \\
Estimated time of availability & 2.35 & 2.91 & 7.21 & 3.45 \\
No display, one per rider & 2.59 & 4.52 & 11.54 & 4.52 \\
Linear, one per rider, after every visit & 5.49 & 6.75 & 14.30 & 9.17 \\
Linear, shared, after every visit & 2.47 & 3.18 & 6.24 & 3.70 \\
Linear, retrained each night & 2.74 (0.6) & 4.73 (2.5) & 39.55 (39.4) & 4.73 (1.8) \\
Neural network, shared, after every visit & 2.45 & 2.77 & 5.12 & 3.08 \\
Neural network, retrained each night & 2.44 & 2.79 & 5.16 & 3.21 \\
\bottomrule
\end{tabular}
\end{table}

\end{document}